\documentclass[preprint,11pt,number,nopreprintline]{elsarticle}
\usepackage[T1]{fontenc}
\usepackage{lmodern}
\usepackage[letterpaper,margin=24mm,top=22mm,bottom=24mm,footskip=12mm]{geometry}
\usepackage{amsmath,amssymb,bm,booktabs}
\usepackage{graphicx}
\usepackage{microtype}
\usepackage{xcolor}
\usepackage{hyperref}
\definecolor{linkink}{HTML}{15546A}
\hypersetup{colorlinks=true,linkcolor=linkink,citecolor=linkink,urlcolor=linkink,
  pdftitle={Distinct responses of mirror symmetries to in-plane magnetic fields and their optical signatures in SnTe(001) slabs},
  pdfauthor={Thi Nga Do, Silvia Barnes, Gabriel Araya, Julia Carpenter},pdfsubject={SnTe(001) surface states and mirror symmetry}}
\biboptions{sort&compress}
\newcommand{\B}{\bm{B}}
\newcommand{\kk}{\bm{k}}
\newcommand{\Bax}{\B\parallel[100]}
\newcommand{\Bdi}{\B\parallel[110]}
\newcommand{\Ma}{M_{(110)}}
\newcommand{\Mb}{M_{(1\bar{1}0)}}
\newcommand{\Ga}{(L_2,L_4)}
\newcommand{\Gb}{(L_1,L_3)}
\newcommand{\meV}{\,\mathrm{meV}}
\newcommand{\tes}{\,\mathrm{T}}
\newcommand{\diff}{\mathrm{d}}
\newcommand{\Tr}{\mathcal{T}}
\newcommand{\slabThickness}{5}
\newcommand{\thickness}{\slabThickness\,\mathrm{nm}}
\begin{document}
\hypersetup{linkcolor=linkink,citecolor=linkink,urlcolor=linkink}
\urlstyle{same}
\begin{frontmatter}
\title{Distinct responses of mirror symmetries to in-plane magnetic fields\\and their optical signatures in SnTe(001) slabs}
\author[tampa]{Thi Nga Do\corref{cor1}}
\author[tampa]{Silvia Barnes}
\author[kinesiology]{Gabriel Araya}
\author[fisheries]{Julia Carpenter}
\address[tampa]{Department of Physics and Astronomy, University of Tampa, Tampa, Florida 33606, USA}
\address[kinesiology]{School of Kinesiology, Auburn University, Auburn, Alabama 36849, USA}
\address[fisheries]{School of Fisheries, Aquaculture, and Aquatic Sciences, Auburn University, Auburn, Alabama 36849, USA}
\cortext[cor1]{Corresponding author, Thi Nga Do (\href{mailto:tdo@ut.edu}{tdo@ut.edu}).}
\begin{abstract}
We investigate how the orientation of an in-plane magnetic field controls mirror symmetry breaking in SnTe(001) slabs and how this symmetry breaking affects optical absorption. Our real-space tight-binding model uses the positions of Sn and Te atoms to calculate the Peierls phase on each bond. We identify the surviving mirrors by comparing the magnetic flux through closed paths of Sn--Te bonds with the flux through their mirror images. A field along $[100]$ breaks both diagonal mirrors, yet the two pairs of surface Dirac cones remain equivalent because the surviving $(100)$ reflection exchanges them. A field along $[110]$ preserves the $(110)$ mirror and breaks the $(1\bar{1}0)$ mirror. The two pairs then respond differently, and the cones on the preserved mirror line remain nearly gapless. The calculated low-energy absorption provides an optical signature of this difference. In the momentum regions studied, a single peak shifts to higher energy for $[100]$, whereas two peaks emerge for $[110]$. These findings suggest that optical absorption can serve as a contactless probe of field-induced mirror symmetry breaking and provide a basis for developing magnetically tunable terahertz devices.
\end{abstract}
\end{frontmatter}
\thispagestyle{plain}

\section{Introduction}
Bulk SnTe is a topological crystalline insulator in its cubic rock-salt phase. Band inversion at the four equivalent bulk $L$ points gives rise to a nonzero mirror Chern number and metallic states on mirror-symmetric surfaces~\cite{Hsieh2012}. On the (001) surface, angle-resolved photoemission spectroscopy reveals Dirac cones near $\bar X$ along the $\bar\Gamma\bar X$ mirror lines~\cite{Tanaka2012}. The four low-energy cones form two pairs on perpendicular lines. On an isolated surface, the two bands at each crossing have opposite mirror eigenvalues and cannot hybridize on the line as long as the corresponding reflection is preserved~\cite{Liu2013}.

The two pairs are equivalent under the fourfold rotation of the undistorted surface. A relative displacement of the Sn and Te sublattices can open gaps in two or all four cones, depending on the direction of the displacement~\cite{Drueppel2014}. In Pb$_{1-x}$Sn$_x$Se, scanning tunneling microscopy reveals a surface distortion that breaks one mirror symmetry and gives mass to one pair of Dirac cones~\cite{Zeljkovic2015}. In SnTe films, uniaxial strain shifts the Dirac cones most strongly along the direction perpendicular to the strain axis~\cite{Walkup2018}. This sensitivity to the direction of a distortion raises the question of whether a magnetic field can distinguish the two pairs of cones while leaving the lattice intact.

An in-plane magnetic field provides a direct way to select which reflections remain symmetries of the electronic Hamiltonian. Because $\B$ is an axial vector, reflection preserves the field component normal to the mirror plane and reverses the components within it~\cite{Serbyn2014}. For $\Bax$, both diagonal mirrors are broken, yet the surviving $(100)$ mirror exchanges the two pairs of cones. For $\Bdi$, the $(110)$ mirror survives and the $(1\bar{1}0)$ mirror is broken. The two pairs are then inequivalent, even at the same field strength.

An important distinction is whether a magnetic field opens a gap at a Dirac point or moves the crossing away from its zero-field position. In the low-energy theory of an isolated SnTe(001) surface, an in-plane Zeeman field can displace the Dirac points while leaving them gapless~\cite{Hsieh2013,Serbyn2014}. A twofold rotation about the surface normal followed by time reversal, $C_{2z}\Tr$, can protect the crossing even when both diagonal mirrors are broken~\cite{Serbyn2014}. A different combined symmetry, reflection followed by time reversal, underlies the dependence of the vortex zero-bias peak on magnetic-field orientation in superconducting SnTe(001)~\cite{Liu2024Vortex}. Here we consider the normal state and the orbital response of a slab of finite thickness.

Even on a single surface, the finite penetration depth of the electronic states allows an in-plane field to couple to orbital motion~\cite{Serbyn2014}. In a thin film, the field can shift the surface dispersions on opposite faces relative to one another~\cite{Zyuzin2011}. Hybridization between opposite surfaces can produce a gap that oscillates with the thickness of SnTe(001) films~\cite{Ozawa2014}. In thin-film models, competition between hybridization and Zeeman coupling can close the gap~\cite{Ezawa2015}, modify the group velocities of the surface bands~\cite{Huong2020}, and change the electronic heat capacity and spin susceptibility~\cite{Bui2020}. How the orbital shift of the surface bands affects absorption depends on the coupling between the two faces.

The energy and intensity of an absorption peak probe different aspects of the surface bands. The energy depends on the separation of the initial and final states, while the intensity also depends on their occupations and optical matrix elements. For SnTe(001), a four-band $\kk\cdot\bm p$ model predicts that temperature and chemical potential control the intensity of a $52\meV$ absorption peak associated with van Hove singularities~\cite{OBrien2021}. In ultrathin topological insulator films, coupling between the two surfaces can give rise to optical anisotropy in a parallel magnetic field~\cite{Parhizgar2015}. Valley populations and optical interference also influence the relative strengths of magneto-optical peaks in (111)-oriented Pb$_{1-x}$Sn$_x$Se~\cite{Ding2025}. In SnTe(001), the magnetic-field orientation determines which mirrors survive, but the absorption spectrum combines transitions from both pairs of surface Dirac cones. Even when symmetry no longer relates the two pairs, their transitions can overlap in energy. We therefore ask whether orbital coupling to an in-plane field makes this loss of equivalence visible in the low-energy absorption spectrum.

We calculate the surface bands and optical absorption of a $\thickness$ SnTe(001) slab for two fixed magnetic-field orientations, $\Bax$ and $\Bdi$. Our real-space tight-binding model uses the Sn and Te positions to identify mirror-related bonds and to evaluate the Peierls phase along each bond~\cite{Peierls1933}. Previous applications of the generalized Peierls substitution to twisted graphene~\cite{Do2022} and to a nodal-line semimetal slab~\cite{Shih2024} considered perpendicular fields. An in-plane field threads the vertical loops formed by bonds in adjacent layers. Comparing the flux through each loop with that through its mirror image gives a gauge-invariant test of the orbital symmetry. The same analysis predicts how the two cone pairs exchange roles for fields along the two diagonals.

We follow the surface bands along the zero-field mirror lines and calculate absorption over the surrounding two-dimensional momentum regions. A large separation on a mirror line can arise either from a gap opening or from a displacement of the cone away from that line. The absorption integral also samples transitions away from the line. We use this distinction to examine why a single low-energy peak shifts to higher energy for $\Bax$, whereas two peaks emerge for $\Bdi$, one close to the zero-field resonance.

Beyond its fundamental significance, the ability to selectively break crystal symmetries through magnetic-field orientation offers opportunities for controlling the optical properties of topological materials without modifying their lattice structure or chemical composition. In particular, the sensitivity of the low-energy absorption spectrum to magnetic-field orientation suggests the possibility of controlling the frequencies at which light is absorbed while maintaining a fixed field strength. Such a mechanism could be useful for developing frequency-selective terahertz absorbers and magneto-optical modulators. Furthermore, optical spectroscopy could provide a contactless approach to investigating the electronic consequences of mirror symmetry breaking in thin films.

\section{Model and methods}
\subsection{Lattice structure and surface states of SnTe(001)}
\label{sec:lattice}
\begin{figure}[htbp]
\centering
\includegraphics[width=\linewidth]{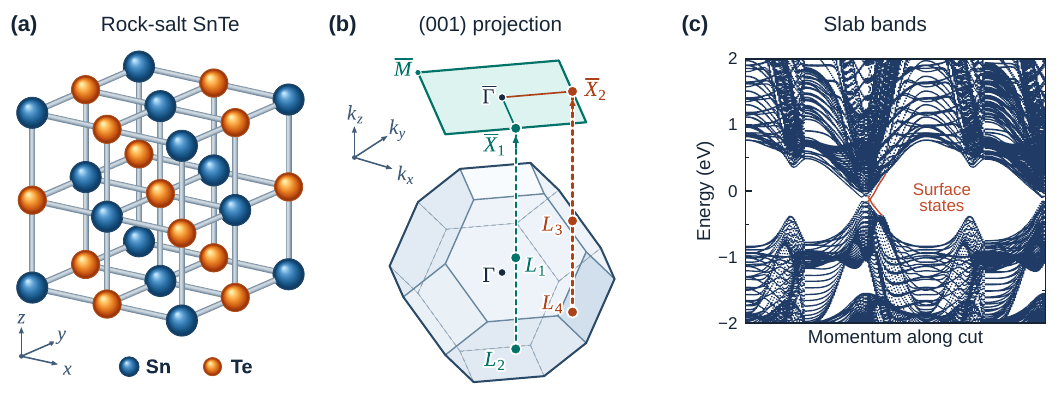}
\caption{(a) Rock-salt crystal structure of SnTe. (b) Bulk and (001) surface Brillouin zones. The four bulk $L$ points project in pairs onto two inequivalent $\bar{X}$ points. (c) Band structure of the SnTe(001) slab. The surface states form four Dirac cones, two near each $\bar{X}$ point.}
\label{fig:structure}
\end{figure}

We model SnTe in the cubic rock-salt structure (space group $Fm\bar{3}m$, No.~225) shown in Fig.~\ref{fig:structure}(a). The Sn and Te atoms form two face-centered cubic (fcc) sublattices displaced by $a/2$ along $[100]$, where $a$ is the conventional cubic lattice constant. In the bulk, each atom has six nearest neighbors of the other species along the cubic axes, forming an octahedron~\cite{Cava2013}.

We take $x$, $y$ and $z$ along $[100]$, $[010]$ and $[001]$, respectively. The slab is periodic in the $xy$ plane and has thickness $d=\thickness$ along $z$. Each (001) layer contains a checkerboard of Sn and Te atoms. The layer spacing $a/2$ agrees with the step height between adjacent terraces measured by scanning tunneling microscopy~\cite{Zhang2014}. The primitive in-plane translations $(a/2)(1,-1,0)$ and $(a/2)(1,1,0)$ define a square surface cell of side $a/\sqrt{2}$.

The first Brillouin zone of the fcc lattice is a truncated octahedron centered at $\Gamma$ [Fig.~\ref{fig:structure}(b)]. The six square faces are centered at $X$ and the eight hexagonal faces at $L$. Opposite $L$ points differ by a reciprocal lattice vector, leaving four distinct valleys related by cubic symmetry.

The (001) surface Brillouin zone is a square with center $\bar\Gamma$ and corners $\bar M$. Projection onto this surface removes the momentum component normal to the slab. Two bulk $L$ valleys therefore project onto each of the two inequivalent edge midpoints~\cite{Liu2013}. The midpoint $\bar X_1$ lies along $[1\bar{1}0]$ and $\bar X_2$ along $[110]$.

At the surface, the two valleys at each $\bar X$ can mix. Along $\bar\Gamma\bar X$, branches with opposite mirror eigenvalues can still cross. On an isolated surface, this produces two Dirac points on opposite sides of each $\bar X$~\cite{Tanaka2012,Liu2013,Zhang2014}. Since opposite edges of the surface zone are equivalent, these points appear near opposite edges when plotted in the first zone. In thin SnTe(001) films, hybridization between opposite surfaces can open a gap~\cite{Ozawa2014}. Our $\thickness$ slab exhibits a small gap at $B=0$.

Figure~\ref{fig:structure}(b) labels the four bulk valleys. In the surface plots that follow, the labels $L_1$ through $L_4$ identify the four cones by their zero-field positions [Fig.~\ref{fig:mirrors}(a)]. The pair $\Ga$ lies along $[1\bar{1}0]$, where the $(110)$ mirror plane intersects the surface. The pair $\Gb$ lies on the perpendicular line along $[110]$, the trace of the $(1\bar{1}0)$ mirror plane. Fourfold symmetry relates the two lines at zero field.

\begingroup
\setlength{\abovedisplayskip}{5pt plus 1pt minus 1pt}
\setlength{\belowdisplayskip}{5pt plus 1pt minus 1pt}
\setlength{\abovedisplayshortskip}{2pt}
\setlength{\belowdisplayshortskip}{4pt}
\subsection{Tight-binding Hamiltonian in an in-plane field}
\label{sec:hopping}
We use the positions of Sn and Te atoms to describe both the crystal symmetry and the orbital coupling to the field. Each hopping path has a direction in the lattice and a height within the slab. The field changes the phase of the hopping amplitude along that path through the generalized Peierls substitution~\cite{Peierls1933,Do2022,Shih2024}. With the field included, the Hamiltonian takes the form
\begin{equation}
 H_B=H_{\mathrm{on}}+\sum_{(m,j)}
 \left[t_{mj}\exp(iG_{mj})\,c_m^\dagger c_j+\mathrm{H.c.}\right].
 \label{eq:tb}
\end{equation}
Here $m$ and $j$ label local electronic states, including their sites and orbitals. The operator $c_m^\dagger c_j$ transfers an electron from $j$ to $m$. We count each hopping pair once and include the reverse process through the Hermitian conjugate. At zero field all phases vanish, leaving the on-site terms $H_{\mathrm{on}}$ and the original hopping amplitudes $t_{mj}$.

For a uniform in-plane field, we choose the vector potential $\bm A=(z-z_0)(B_y,-B_x,0)$. It depends only on height, so the slab retains its in-plane translational symmetry. For an electron of charge $-e$, with $e>0$, our convention for $c_m^\dagger c_j$ gives the phase along a straight bond as
\begin{equation}
 G_{mj}=\frac{e}{\hbar}\int_{\bm r_m}^{\bm r_j}\bm A\cdot\diff\bm r
 =\frac{e}{\hbar}(\bar z-z_0)(B_y\Delta x-B_x\Delta y).
 \label{eq:bond}
\end{equation}
Here $\bar z$ is the height of the bond midpoint, $z_0$ is the reference height, and $\Delta x$ and $\Delta y$ are the in-plane components of the displacement from $m$ to $j$. Two parallel bonds at different heights can therefore acquire different phases. A bond parallel to the field acquires no phase in this gauge. We diagonalize the Hamiltonian at each in-plane wave vector $\kk$ to obtain the band energies and wave functions.

\subsection{Interband absorption}
Light induces transitions between occupied and empty states at the same in-plane momentum in the long-wavelength limit. We use Fermi's golden rule~\cite{Brems2018} to sum these transitions over the selected two-dimensional regions around the cones. For valence band $v$ and conduction band $c$, the photon energy must match the direct separation $\Delta E_{cv}(\kk)=E_c(\kk)-E_v(\kk)$. With Lorentzian broadening of half-width $\Gamma$~\cite{Do2016}, the relative absorption is
\begin{equation}
 A(\omega)\propto\sum_{v,c}\int\frac{\diff^2k}{(2\pi)^2}\,
 W_{cv}(\kk)\,
 \frac{\Gamma}{[\hbar\omega-\Delta E_{cv}(\kk)]^2+\Gamma^2}.
 \label{eq:optics}
\end{equation}
The optical weight $W_{cv}$ measures how strongly light couples the two states. We evaluate it by taking the momentum matrix element along the light polarization, dividing by the free-electron mass and squaring the magnitude. For partial occupations, the weight also includes the difference between the initial and final occupations. States with the same transition energy can therefore contribute very different intensities to the spectrum.
\par
\endgroup

\section{Results and Discussion}
\label{sec:results}
\subsection{Mirror symmetry breaking under an in-plane magnetic field}
\label{sec:mirrors}
\begingroup
\setlength{\abovedisplayskip}{4pt plus 1pt minus 1pt}
\setlength{\abovedisplayshortskip}{2pt}
\setlength{\belowdisplayskip}{4pt plus 1pt minus 1pt}
\setlength{\belowdisplayshortskip}{3pt}
\setlength{\abovecaptionskip}{3pt}
\setlength{\intextsep}{6pt plus 1pt minus 1pt}
Two different roles of mirror symmetry determine how the surface cones respond to the field. A mirror can keep the two branches of a cone from mixing along a particular line in momentum space. A different mirror can exchange the two pairs of cones, requiring them to have identical dispersions at reflected momenta. Figure~\ref{fig:mirrors} shows how the magnetic-field orientation distinguishes these two roles.

The field is an axial vector. Reflection leaves the component normal to the mirror plane unchanged and reverses the component within the plane~\cite{Serbyn2014}. A mirror of the zero-field slab therefore survives as a unitary symmetry at finite field only when the field is perpendicular to that plane. The normals to the two diagonal planes are both in the surface plane, along $[110]$ and $[1\bar{1}0]$.

\begin{figure}[htbp]
\centering
\includegraphics[width=.90\linewidth]{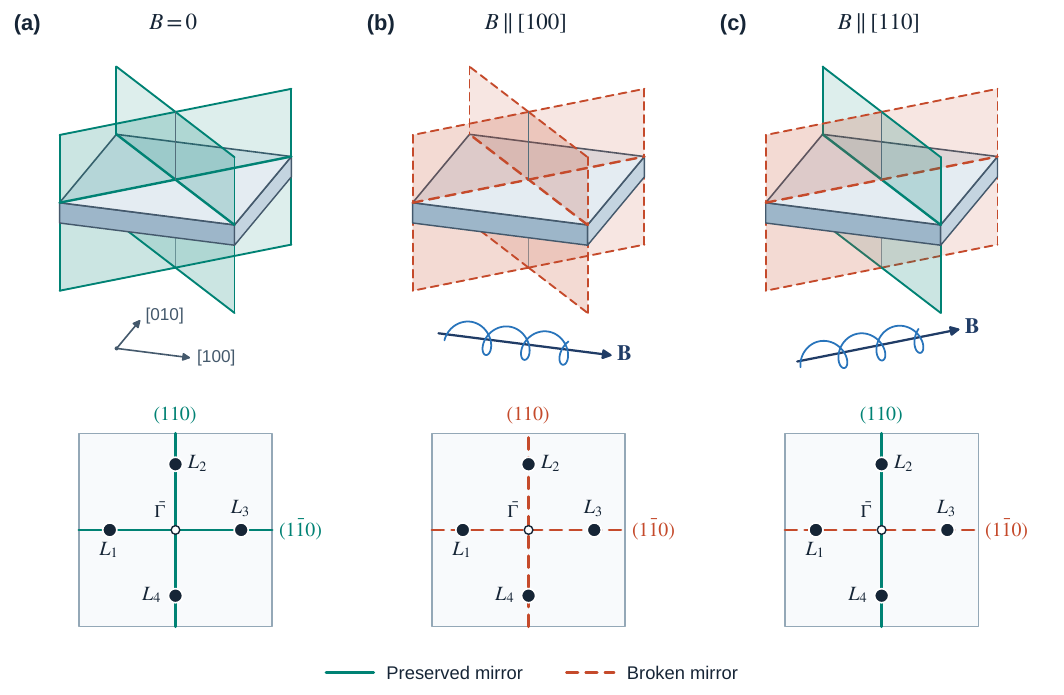}
\caption{The two diagonal mirror-symmetry planes of the SnTe(001) slab, $(110)$ and $(1\bar{1}0)$, with corresponding mirror reflection operators $\Ma$ and $\Mb$, respectively. (a) Mirror symmetry with respect to both planes is preserved at zero field. (b) A magnetic field along $[100]$ breaks both mirror symmetries. (c) A magnetic field along $[110]$ preserves $\Ma$ and breaks $\Mb$. Green solid and red dashed lines denote preserved and broken unitary mirror symmetries, respectively. The lower diagrams show the zero-field positions of the two pairs of Dirac cones for reference. The helices schematically illustrate the orbital motion of electrons about the magnetic-field axis.}
\label{fig:mirrors}
\end{figure}

A field along $[100]$ is oblique to both diagonal mirror planes and breaks both reflections [Fig.~\ref{fig:mirrors}(b)]. It is, however, perpendicular to the $(100)$ plane. Reflection in this plane exchanges the two diagonal lines and keeps the two cone pairs equivalent. The field can change the dispersion of both pairs, but it must change them in the same way at mirror-related momenta.

A field along $[110]$ is normal to the $(110)$ plane and lies in the $(1\bar{1}0)$ plane [Fig.~\ref{fig:mirrors}(c)]. The first reflection preserves the field and the second reverses it. The second reflection can still be a symmetry when combined with time reversal. The $(100)$ reflection now changes the field direction, so it no longer requires the two pairs to respond alike.

The real-space model shows how this distinction arises on individual Sn--Te bonds. In Fig.~\ref{fig:loops}(a), an electron can reach the opposite corner of a square by taking a vertical hop followed by a horizontal hop, or by taking the horizontal hop first. The relative phase of these two paths affects their interference. Following the first path and returning along the second encloses a vertical square of side $a/2$. Even a field parallel to the slab can pass through this square.

With the sign convention of Eq.~\eqref{eq:bond}, the phase around a loop equals $2\pi$ times its signed flux in units of the flux quantum $h/e$. The arrows in Fig.~\ref{fig:loops}(a) orient the areas of $C_x$ and $C_y$ along $+y$ and $-x$, respectively. Their phases are therefore
\begin{equation}
 \phi_x=\frac{ea^2}{4\hbar}B_y,\qquad
 \phi_y=-\frac{ea^2}{4\hbar}B_x.
 \label{eq:loop}
\end{equation}
In the gauge used in Sec.~\ref{sec:hopping}, only the two horizontal hops contribute. Changing the gauge redistributes the phase among the bonds but leaves the loop phase unchanged modulo $2\pi$. We verified this numerically by repeating the line integrals in the symmetric gauge $\bm A=\B\times\bm r/2$.

\begin{figure}[htbp]
\centering
\includegraphics[width=\linewidth]{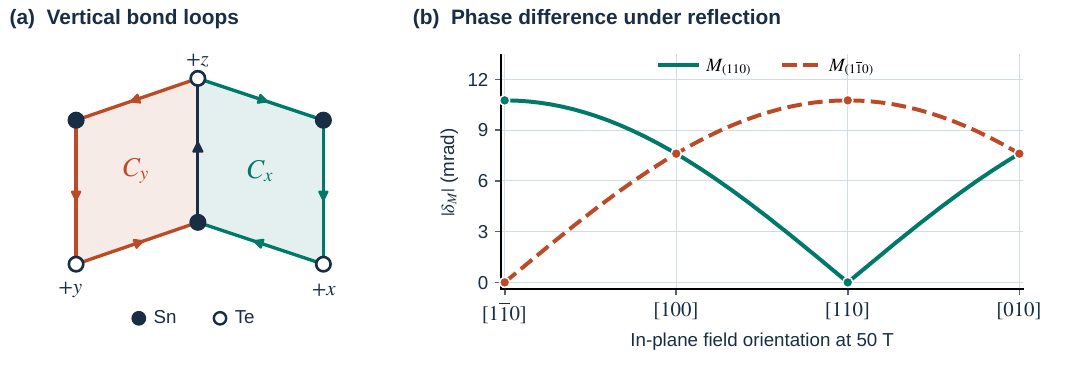}
\caption{Orbital phases on the SnTe lattice. (a) The arrows indicate the direction of traversal of the Sn--Te loops $C_x$ and $C_y$. (b) Absolute phase difference between $C_x$ and its image under each diagonal reflection at $50\tes$. The curves follow from Eqs.~\eqref{eq:loop} and~\eqref{eq:mirrorflux} for $a=0.633\,\mathrm{nm}$~\cite{Zhang2014}. The markers indicate crystallographic directions.}
\label{fig:loops}
\end{figure}

Figure~\ref{fig:loops}(b) compares the phase around $C_x$ with the phase around its reflected path at the same applied field. A mirror must preserve this phase. A difference that persists modulo $2\pi$ cannot be removed by a change of gauge and signals broken mirror symmetry. The $(110)$ mirror takes a step along $+x$ into a step along $-y$, while the $(1\bar{1}0)$ mirror takes it into $+y$. The reflected loops thus have phases $-\phi_y$ and $+\phi_y$, respectively. Subtracting each from $\phi_x$ gives
\begin{equation}
 \delta_{110}=\phi_x+\phi_y,\qquad
 \delta_{1\bar{1}0}=\phi_x-\phi_y.
 \label{eq:mirrorflux}
\end{equation}
For the uniform in-plane fields considered here, each curve reaches zero when the field is normal to the corresponding mirror plane. A zero means that the loop and its image enclose the same signed flux. The flux itself can be finite.

For a field of $50\tes$ along $[110]$, the two loop phases are $+5.38$ and $-5.38$~mrad. The $(110)$ reflection preserves the phase of $C_x$, while the other diagonal reflection reverses it and gives a difference of $10.76$~mrad. The mirrors exchange roles for a field along $[1\bar{1}0]$. For $[100]$, both differences have magnitude $7.61$~mrad. Both diagonal mirrors are then broken, yet the $(100)$ reflection preserves the flux because the field lies in the plane of $C_x$. The loop phases identify the surviving symmetries. The size of an energy gap also depends on the states that can mix.
\par
\endgroup

\subsection{Field evolution of the surface bands}
\label{sec:bands}
\begingroup
\setlength{\intextsep}{6pt plus 1pt minus 1pt}
\setlength{\floatsep}{8pt plus 1pt minus 1pt}
The small zero-field gap in the $\thickness$ slab reflects the overlap between states on opposite faces. In calculations for slabs from five to nine layers, the gap decreases as the thickness increases and the overlap weakens. The trend over this range is consistent with hybridization between the two surfaces~\cite{Ozawa2014}. In the thick-slab limit, the faces decouple and each surface can support mirror-protected Dirac crossings.

Figure~\ref{fig:bands} follows the surface bands along the same two diagonal lines at every field. Keeping the cuts fixed lets us compare states at the same crystal momenta. At zero field, fourfold rotation relates the two lines. At finite field, the decisive question is whether a surviving reflection still takes one line into the other.

\begin{figure}[htbp]
\centering
\includegraphics[width=\linewidth]{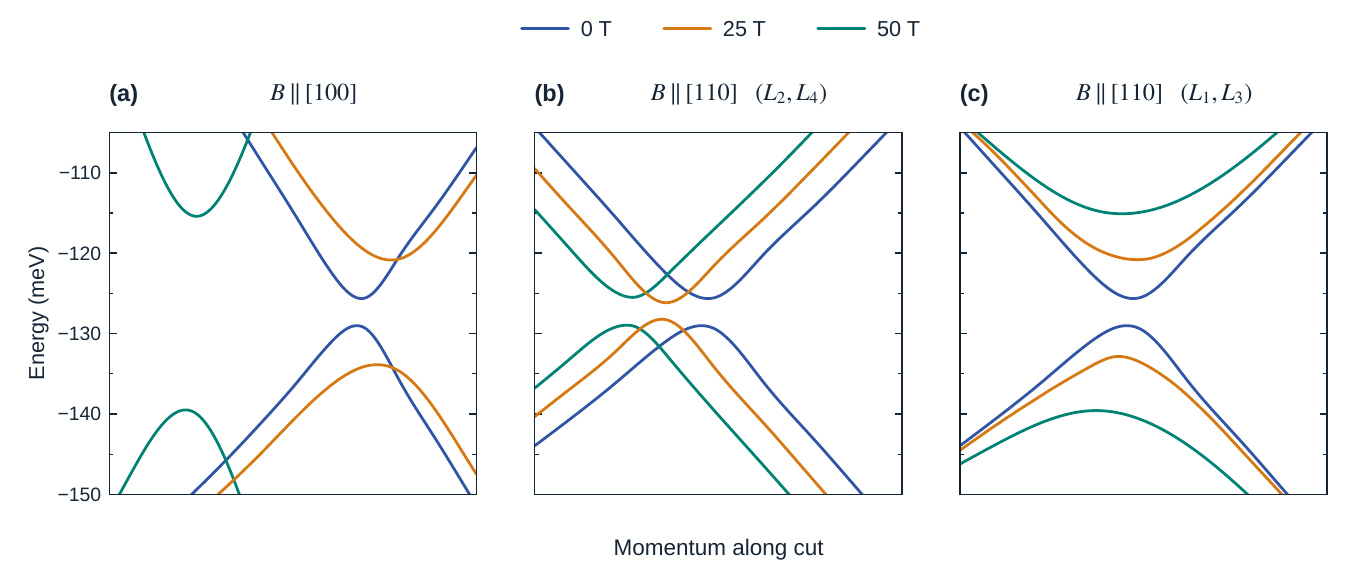}
\caption{Surface bands of the SnTe(001) slab at $B=0$, $25$ and $50\tes$ for (a) $\Bax$ and (b, c) $\Bdi$. Panels (b) and (c) show the cuts through $\Ga$ and $\Gb$ along $[1\bar{1}0]$ and $[110]$, respectively.}
\label{fig:bands}
\end{figure}

\begin{table}[htbp]
\centering
\caption{Band separations for the cuts in Fig.~\ref{fig:bands}.}
\label{tab:cuts}
\begin{tabular*}{.91\linewidth}{@{\extracolsep{\fill}}llrrr@{}}
\toprule
\makebox[65.27826pt][l]{Magnetic field} & Surface cut & $0\tes$ & $25\tes$ & $50\tes$ \\
\midrule
$[100]$ & Fig.~\ref{fig:bands}(a) & $3.5\meV$ & $13\meV$ & $24\meV$ \\
$[110]$ & $\Ga$, Fig.~\ref{fig:bands}(b) & $3.5\meV$ & $3.5\meV$ & $3.5\meV$ \\
$[110]$ & $\Gb$, Fig.~\ref{fig:bands}(c) & $3.5\meV$ & $12\meV$ & $25\meV$ \\
\bottomrule
\end{tabular*}
\end{table}

For a field along $[100]$, the $(100)$ reflection still exchanges the two lines. A single cut therefore represents both pairs [Fig.~\ref{fig:bands}(a)]. The smallest separation along the cut increases from $3.5\meV$ at zero field to $13\meV$ at $25\tes$ and $24\meV$ at $50\tes$ (Table~\ref{tab:cuts}).

For a field along $[110]$, the two cuts behave differently. On the preserved mirror line through $\Ga$, the point of closest approach moves along the line while the branches remain close in energy [Fig.~\ref{fig:bands}(b)]. On the perpendicular cut through $\Gb$, the separation grows to $12\meV$ at $25\tes$ and $25\meV$ at $50\tes$ [Fig.~\ref{fig:bands}(c)]. The two large separations in panels (a) and (c) look similar at $50\tes$, but only in panel (a) does the same separation apply to both pairs.
\par
\endgroup

On a preserved mirror line, the two branches of an isolated surface cone have opposite mirror eigenvalues. Reflection changes the sign of the coupling between them while leaving the Hamiltonian unchanged. The coupling must therefore vanish. This explains why the crossing can move along the line without opening a gap on a single surface. In a slab, states of the same mirror eigenvalue on opposite faces can still mix, so a small residual gap is compatible with the preserved mirror.

Breaking the mirror allows mixing on the original line. It also allows the point of closest approach to move away from that line. Even when both diagonal mirrors are broken, a twofold rotation about the surface normal followed by time reversal can protect an isolated surface crossing~\cite{Serbyn2014}. The distinction between displacement and gap opening is therefore essential when interpreting Fig.~\ref{fig:bands}.

The orbital motion helps explain the direction of the displacement. An electron moving parallel to the field feels no magnetic force. For motion across the field, the Lorentz force points toward one face of the slab and reverses when the velocity reverses. Confinement restricts this motion, but a state that extends over several layers still samples different Peierls phases~\cite{Zyuzin2011,Serbyn2014}. In the lattice model, the phase difference between parallel bonds at different heights acts as a relative wave-vector offset perpendicular to the field.

For two planes separated by $\Delta z$, Eq.~\eqref{eq:bond} gives the relative offset
\begin{equation}
 \Delta k_{\mathrm{orb}}=\frac{eB\Delta z}{\hbar}=\frac{\Delta z}{\ell_B^2}.
 \label{eq:flux}
\end{equation}
Here $\ell_B=\sqrt{\hbar/(eB)}$ is the magnetic length. The loops in Fig.~\ref{fig:loops}(a) span adjacent planes separated by $a/2$. Across the full $\thickness$ slab, the magnetic length of $5.13\,\mathrm{nm}$ at $25\tes$ gives a relative offset of $0.190\,\mathrm{nm}^{-1}$. This doubles to $0.380\,\mathrm{nm}^{-1}$ at $50\tes$. The displacement of a band minimum depends on the distribution of the surface states among the layers and on the coupling between the two faces.

For a field along $[100]$, the offset lies along the $[010]$ axis and projects equally in magnitude onto the two diagonal cuts. For a field along $[110]$, it is parallel to the cut through $\Ga$ and perpendicular to the cut through $\Gb$. A fixed cut can therefore follow the motion of one minimum and miss the other. Increasing the number of points along the original cut cannot recover a minimum displaced in the perpendicular direction.

To distinguish these effects, we compare the upper and lower surface bands at the same momentum. The smallest separation along a cut gives an upper bound on the minimum direct gap in the surrounding two-dimensional region. The two values coincide only if the cut passes through a minimum. If the mirror survives, it maps any minimum away from the line onto a second minimum on the opposite side. A unique minimum in a mirror-symmetric region must therefore lie on the line.

Figure~\ref{fig:gapmaps} illustrates this geometry. Each ellipse joins momenta with equal band separation. In panels (a) and (b), the minima on the fixed cuts (squares) lie away from the minima in the momentum plane (diamonds). In panel (c) both markers coincide on the preserved mirror line. In panel (d) the minimum moves away from the cut. The bands can then appear much farther apart along the cut than they are at the displaced minimum.

\begingroup
\setlength{\intextsep}{8pt plus 2pt minus 1pt}
\begin{figure}[htbp]
\centering
\includegraphics[width=.83\linewidth]{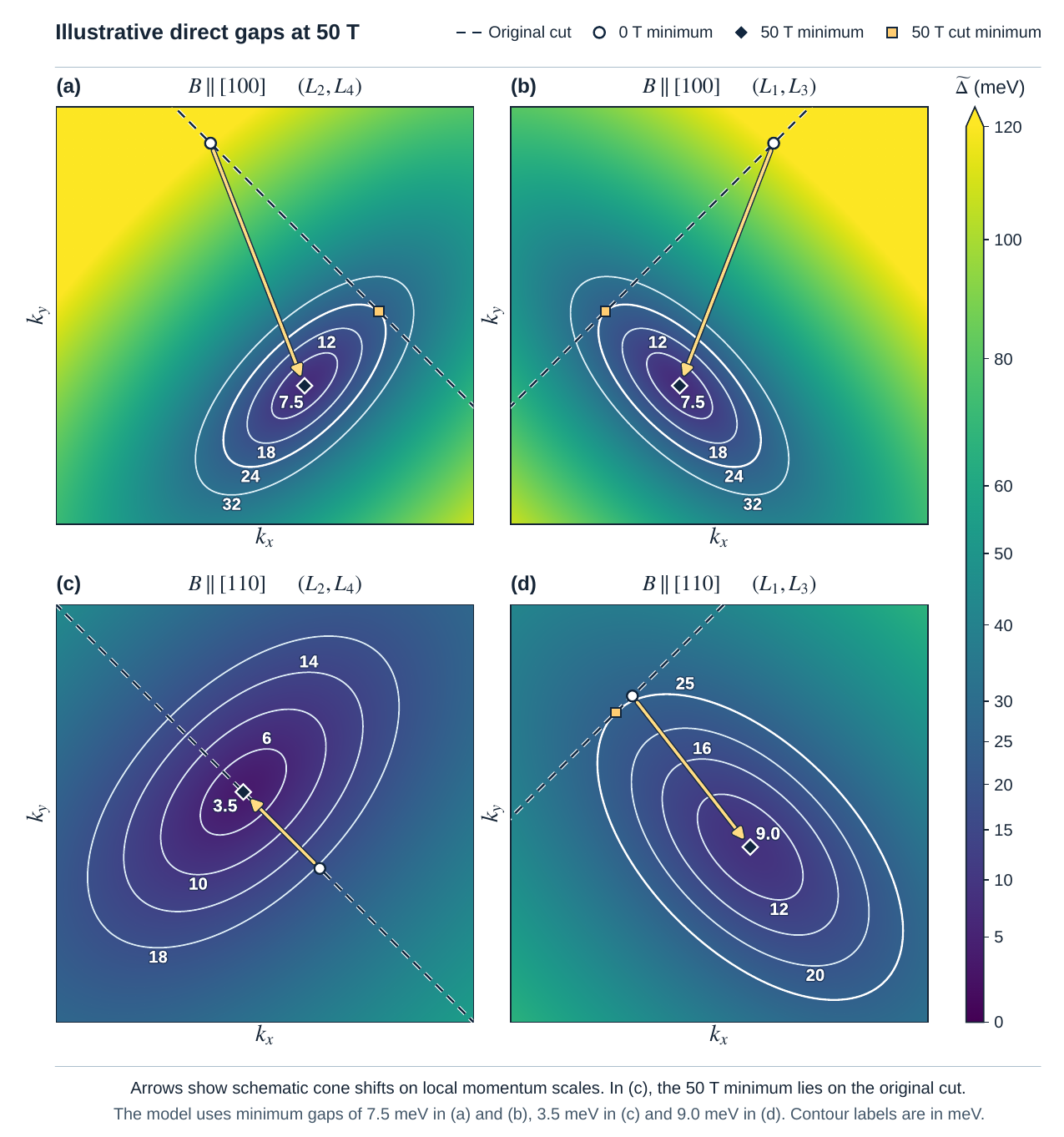}
\caption{Illustrative maps of the direct gap at $50\tes$ for (a, b) $\Bax$ and (c, d) $\Bdi$. The left and right columns represent $\Ga$ and $\Gb$, respectively. Arrows connect the zero-field positions (circles) to the model minima at $50\tes$ (diamonds). Squares mark the minima on the original cuts (dashed lines). In (c), the two minima coincide. The axes are local momentum coordinates.}
\label{fig:gapmaps}
\end{figure}

Reflection in the $(100)$ plane exchanges the two cone pairs and maps a field along $[110]$ onto one along $[1\bar{1}0]$. The two pairs must therefore exchange roles. For a $50\tes$ field along $[1\bar{1}0]$, we predict cut separations of $25\meV$ for $\Ga$ and $3.5\meV$ for $\Gb$. This prediction follows directly from Table~\ref{tab:cuts} and reflection symmetry.

For each pair, consider the smallest direct gap in the regions around its two cones. When the regions are related by reflection, the two gaps are equal for a field along $[100]$. Switching the field from one diagonal to the other reverses which pair has the larger gap whenever the gaps differ.

The $(100)$ and $(010)$ reflections each exchange the pairs and reverse one field component. The gap difference must change sign when either component alone is reversed. If it varies analytically near zero field, the lowest allowed term is proportional to $B_xB_y$, or $B^2\sin(2\theta)$ for an angle $\theta$ measured from $[100]$ toward $[010]$. This term is largest in magnitude along the diagonals. The electronic structure determines its sign and strength.
\par
\endgroup

\begingroup
\setlength{\intextsep}{9pt plus 1pt minus 1pt}
\subsection{Low-energy optical absorption}
\label{sec:absorption}
The two field orientations produce distinct low-energy spectra in the momentum regions studied. For a field along $[100]$, the dominant peak moves from about $4.3\meV$ at zero field to $7.5\meV$ at $50\tes$ [Fig.~\ref{fig:optics}(a)]. For a field along $[110]$, two peaks appear at $4.0$ and $9.0\meV$ [Fig.~\ref{fig:optics}(b)]. The lower peak remains close to the zero-field feature.

\begin{figure}[htbp]
\centering
\includegraphics[width=\linewidth]{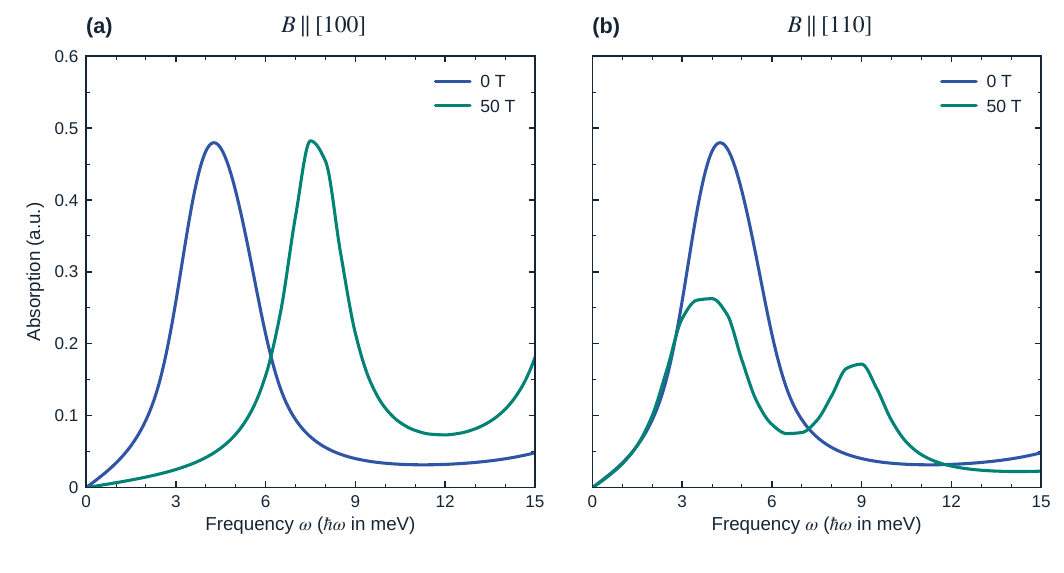}
\caption{Optical absorption of the SnTe(001) slab at $0$ and $50\tes$ for (a) $\Bax$ and (b) $\Bdi$.}
\label{fig:optics}
\end{figure}

The layer dependence of the orbital coupling links these spectra to the mirror test in Fig.~\ref{fig:loops}. For electrons confined to a single plane, the vector potential is constant. A common shift of the momentum origin then leaves every transition energy unchanged. In the slab, the two faces experience different orbital shifts. Their hybridization can change both the band separations and the optical matrix elements~\cite{Zyuzin2011,Ozawa2014}. The same Sn--Te hopping amplitudes that determine which mirrors survive also determine which transitions carry optical weight.

Absorption samples a two-dimensional region around each cone, including momenta away from the band cuts. Its onset approaches the minimum direct gap as the broadening tends to zero, provided that the transition at the gap is optically allowed and the initial and final states have the required occupations. The strongest peak can occur at a higher energy. Where the two bands are nearly parallel, many momenta contribute at almost the same transition energy. Their combined optical weight can exceed that of the states at the minimum.

For a field along $[100]$, the surviving $(100)$ mirror relates the transition energies of the two cone pairs. Their contributions can overlap in a single peak. The $7.5\meV$ resonance is well below the smallest separation of $24\meV$ on the original cut. If the two surface branches in Fig.~\ref{fig:bands}(a) give rise to this resonance, the corresponding transitions must occur away from that cut. Figure~\ref{fig:gapmaps}(a,b) illustrates the limiting case in which the local gap equals the peak energy. A smaller gap is also consistent with a peak at $7.5\meV$ if the strongest transitions lie above the onset.

For a field along $[110]$, the preserved $(110)$ mirror distinguishes the pair on its mirror line from the pair on the perpendicular line. Near $\Ga$, the branches in Fig.~\ref{fig:bands}(b) reach a separation of $4.0\meV$ on either side of the displaced minimum. These states can contribute to the lower peak. Near $\Gb$, the smallest separation along the original cut is $25\meV$. A transition at $9.0\meV$ between these branches would have to occur away from the cut, as illustrated in Fig.~\ref{fig:gapmaps}(d).

The model map in panel (d) uses the upper peak energy of $9.0\meV$ as its minimum gap. In these maps, only $\Ga$ reaches a separation of $4.0\meV$, while both pairs reach $9.0\meV$. The two optical peaks are separated by $5.0\meV$ even though the band separations on the two cuts differ by more than $20\meV$. This contrast shows why the optical splitting must be interpreted in terms of transitions throughout the surrounding region.

The reflection that exchanges the two diagonal field orientations also exchanges the optical contributions of the two pairs. If the integration regions and light polarization are reflected with the field, the summed spectrum remains unchanged. The same holds after averaging over two orthogonal in-plane polarizations on mirror-related regions. Thus a double peak can signal a loss of equivalence between the cone pairs without identifying which diagonal mirror survives.

A polarization measurement could test a separate consequence of the surviving mirror. At normal incidence, the $(100)$ mirror for a field along $[100]$ exchanges the two diagonal directions of linear polarization. The corresponding spectra must agree when the integration region respects this mirror. For a field along $[110]$, the two responses may differ, so linear dichroism is allowed.
\par
\endgroup

\section{Conclusions}

Magnetic-field orientation determines which mirror symmetries of the lattice survive in the electronic Hamiltonian. Our real-space tight-binding model establishes a direct connection between the crystal structure and the orbital response to an in-plane magnetic field. The same atomic positions that define the mirror planes determine the magnetic flux through closed paths of Sn--Te bonds spanning adjacent layers, allowing selective mirror symmetry breaking without distorting the lattice.

In SnTe(001) slabs, a field along $[100]$ breaks both diagonal mirror symmetries, yet the surviving $(100)$ mirror keeps the two pairs of Dirac cones equivalent. A field along $[110]$ preserves the $(110)$ mirror and allows the two pairs to respond differently. Applying the field along the other diagonal should exchange their roles.

The calculated absorption peak shifts to higher energy for $[100]$ and splits into two distinct peaks for $[110]$. Optical absorption can reveal low-energy transitions near displaced Dirac cones that are missed by fixed momentum cuts, providing a contactless probe of field-induced mirror symmetry breaking. If this spectral contrast persists at lower magnetic fields, it could be exploited in the development of magnetically tunable terahertz absorbers and optical modulators. More broadly, the present approach could be extended to other crystalline materials with symmetry-protected electronic states.

\section*{Acknowledgments}

The authors gratefully acknowledge financial support from the University of Tampa through the Research Innovation and Scholarly Excellence (RISE) Grant (Grant No. GR3713).

\begingroup
\setlength{\bibsep}{3pt plus .5pt minus .3pt}
\renewcommand{\bibfont}{\small}
\interlinepenalty=10000

\endgroup

\end{document}